\documentclass[10pt]{article}
\usepackage{rbpreprint}
\usepackage{graphicx}
\usepackage{textcomp}
\usepackage{booktabs}
\usepackage{tabularx}
\usepackage{array}
\usepackage{amsmath,amssymb}
\usepackage{enumitem}
\usepackage{cite}
\usepackage[colorlinks=true,linkcolor=rblink,citecolor=rblink,urlcolor=rblink]{hyperref}
\usepackage{url}
\usepackage{placeins}

\definecolor{okgreen}{RGB}{20,125,100}

\hypersetup{
  pdftitle={A 1.8-V Second-Order VCO Delta-Sigma ADC with Linear V-to-I and On-Chip Sinc3 CIC in 130-nm CMOS},
  pdfauthor={Zhishuai Zhang},
}

\title{A 1.8-V Second-Order VCO $\Delta\Sigma$ ADC with Linear V-to-I and On-Chip Sinc\textsuperscript{3} CIC in 130-nm CMOS}
\byline{Zhishuai Zhang\\
{\mdseries ETH Zurich}}
\abstracttext{%
We present a 1.8-V pseudo-differential second-order continuous-time VCO $\Delta\Sigma$ ADC in SkyWater 130-nm CMOS designed, laid out, and signed off with minimal human guidance using four AI models (Gemini 4 Neon, MiniMax M4, Claude Opus 5.5, and Claude Fable 5.2) driving open-source EDA and showcase workflows under Git, without GUI-based manual layout. Built inside a single Tiny Tapeout $1\times2$ analog tile ($0.036\text{ mm}^2$, $50\text{ kHz}$ bandwidth, $20\text{ MHz}$ clock), the chip addresses the core linearity and stability bottlenecks of ring-VCO modulators by combining a gain-boosted linear V-to-I stage with ratio-tracked current subtraction, matched $4\times$ NRZ DAC drivers for edge symmetry, and a zero-static-power active anti-latchup clamp, paired with a clock-gated on-chip $\text{Sinc}^3$ CIC decimator that outputs 15-bit PCM at lower I/O power while retaining a raw phase-bypass mode for bench debug. In all-transistor BSIM4 post-layout simulations, the converter reaches \textbf{77.2--79.5\,dB SNDR} ($74.3$--$80.0\text{ dB}$ across PVT and supply corners) and a $158.4\text{ dB}$ Schreier FoM including thermal noise at $301\,\mu\text{W}$ modulator power, passing DRC, LVS, timing, and Tiny Tapeout precheck sign-off.}
\metadata{Project Page}{\url{https://vco-dsm.tokenzhang.com}}
\metadata{Repository}{\url{https://github.com/Arcadia-1/tt-vco-adc}}
\metadata{Schematics}{\url{https://analog-canvas.tokenzhang.com/g/xjr6hy5ce5}}

\begin{document}
\maketitle

\section{Introduction}
\label{sec:intro}
Voltage-controlled oscillator (VCO)-based analog-to-digital converters replace power-hungry comparators and precision multibit DACs with compact, time-domain phase quantizers that scale naturally in standard CMOS~\cite{straayer2008,taylor2010}. Operated open-loop, however, a current-starved ring oscillator suffers severe voltage-to-frequency nonlinearity that limits distortion to $40$--$50\text{ dB}$. Closing a continuous-time negative-feedback loop around an active OTA-C integrator and a 7-stage ring VCO resolves both limitations: loop gain suppresses VCO nonlinearity in-band, the cascade of analog and phase integration delivers true second-order ($+40\text{ dB/dec}$) noise shaping, and sampling all seven ring phases provides a 7-level quantizer whose continuous rotation acts as first-order intrinsic dynamic element matching (DEM) across the resistor DAC~\cite{straayer2008,xing2015}.

Achieving near-thermal-noise-limited linearity and robust startup inside a compact $161.0\times225.76\,\mu\text{m}^2$ ($0.036\text{ mm}^2$) single-supply $1.8\text{ V}$ tile requires overcoming three circuit-level bottlenecks:
\begin{enumerate}[leftmargin=*,itemsep=2pt]
  \item \textbf{V-to-I Distortion Floor:} Simple source degeneration of the ring-VCO drive transistor yields limited degeneration loop gain, leaving residual $V_{GS}$ nonlinearity that dominates edge-of-band third-harmonic distortion ($\text{HD3}$).
  \item \textbf{NRZ DAC Edge Asymmetry:} Rise-to-fall skew and routing imbalance in the feedback XOR drivers inject pulse-area errors directly into the virtual-ground summing node, elevating second-harmonic distortion ($\text{HD2}$).
  \item \textbf{Phase-Aliasing Latch-Up ($f_{\text{VCO}}>0.75 f_s$):} During unreset startup or rail overload, excessive control voltage can push the ring above $0.75 f_s=15\text{ MHz}$, inverting XOR feedback polarity into latch-up.
\end{enumerate}

\begin{figure}[t]
\centering
\includegraphics[width=\textwidth]{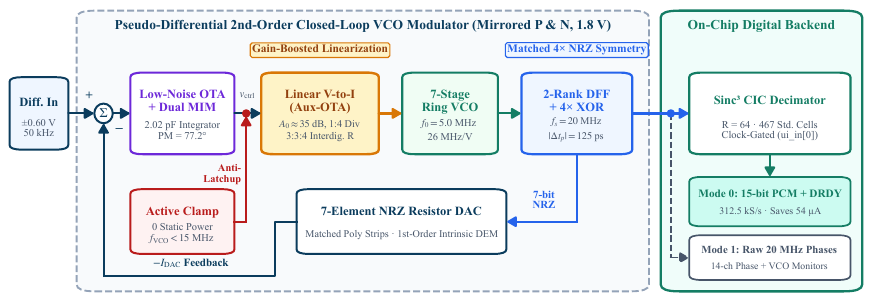}
\caption{System and signal-flow architecture of the proposed VCO $\Delta\Sigma$ ADC. Two mirrored second-order continuous-time loops sample 7-stage current-starved ring VCOs at $f_s=20\text{ MHz}$ ($\text{OSR}=200$), combining a gain-boosted linear V-to-I stage (amber), matched $4\times$-drive NRZ DAC drivers (blue), a zero-static-power active clamp (red), and a clock-gated dual-mode $\text{Sinc}^3$ CIC decimator (teal) inside a $161.0\times225.76\,\mu\text{m}^2$ Tiny Tapeout $1\times2$ tile.}
\label{fig:arch}
\end{figure}

This work resolves all three circuit bottlenecks inside a single $1\times2$ Tiny Tapeout tile and integrates a clock-gated on-chip $\text{Sinc}^3$ CIC decimator in the lower tile region to lower I/O rate and pad power while keeping a raw phase-bypass mode (Figure~\ref{fig:arch}). From initial netlist to final GDS submission over roughly ten days, the project was executed under minimal human guidance through a Git-managed open-source EDA workflow (\texttt{ngspice}, Magic, Netgen, OpenROAD, and CI) without GUI layout editing: Claude Opus 5.5 built the initial architecture, netlists, procedural layout scripts, and verification baseline; MiniMax M4 conducted adversarial design, verification, and documentation audits that uncovered dozens of real bugs; Gemini 4 Neon synthesized the audit findings to complete the final V3 circuit upgrades (linearized V-to-I, $4\times$ matched DAC drivers, active clamp, on-chip CIC, and pre-tapeout \texttt{XMvrst} reset fix) and full physical/timing sign-off; and Claude Fable 5.2 designed the interactive 3D GDS web showcase.

The remainder of this report is organized as follows. Section~\ref{sec:arch} presents the second-order VCO $\Delta\Sigma$ architecture and key analog circuit techniques. Section~\ref{sec:analysis} analyzes dual-loop stability and the full-path noise budget. Section~\ref{sec:impl} details the prototype implementation, including the on-chip $\text{Sinc}^3$ CIC decimator, procedural layout floorplan, and physical sign-off. Section~\ref{sec:results} presents the post-layout verification results, performance summary, and planned bench bring-up. Finally, Section~\ref{sec:conclusion} concludes this report.

\section{Second-Order VCO \texorpdfstring{$\Delta\Sigma$}{Delta-Sigma} Architecture and Circuit Techniques}
\label{sec:arch}
\subsection{Pseudo-Differential Loop and Noise Transfer}
\begin{figure}[t]
\centering
\includegraphics[width=\textwidth]{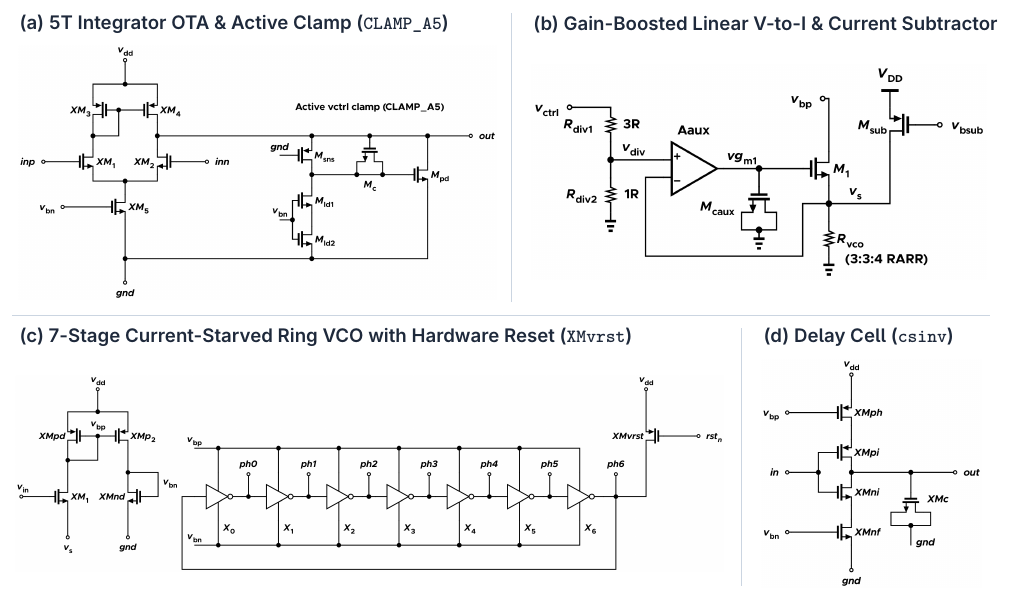}
\caption{Transistor-level schematics of the core analog blocks drawn in \href{https://analog-canvas.tokenzhang.com/g/xjr6hy5ce5}{Analog Canvas}: (a)~common-centroid 5T integrator OTA with abutted zero-static-power Miller-compensated active clamp (\texttt{CLAMP\_A5}); (b)~gain-boosted linear V-to-I stage with $1{:}4$ resistive divider, auxiliary PMOS-input OTA ($A_{\text{aux}}$), and ratio-tracked PMOS current subtractor ($M_{\text{sub}}$); (c)~7-stage current-starved ring VCO with hardware reset transistor (\texttt{XMvrst}); (d)~current-starved delay cell (\texttt{csinv}).}
\label{fig:schematics}
\end{figure}

As shown in Figure~\ref{fig:arch}, two mirror-symmetric half-channels process complementary inputs around mid-supply ($V_{\text{ref}}=0.90\text{ V}$, $\pm0.60\text{ V}$ differential full scale). In each half, the input resistor and seven NRZ feedback resistors are carved from identical high-resistance polysilicon strips so absolute sheet-resistance spread cancels out of full-scale gain:
\begin{equation}
  V_{\text{FS,diff}} = 2\,\frac{7 R_{\text{in}}}{R_d}\,\frac{V_{DD}}{2} = \pm0.604\text{ V}.
\end{equation}
A low-noise common-centroid 5T OTA (Figure~\ref{fig:schematics}(a)) drives dual parallel metal-3/metal-4 MIM capacitors ($C_{\text{int}}=2.02\text{ pF}$, integrator unity-gain frequency $f_{\text{int}}=(2\pi R_{\text{in}} C_{\text{int}})^{-1}=1.58\text{ MHz}$). Its output modulates a 7-stage current-starved ring VCO (Figure~\ref{fig:schematics}(c)--(d)) centered at $f_0=f_s/4=5.0\text{ MHz}$ ($K_{\text{VCO}}\approx26\text{ MHz/V}$), with a minimal-area PMOS hardware reset switch (\texttt{XMvrst}) on $\text{ph}_6$ ensuring clean single-edge startup. Two-rank flip-flops and XOR gates differentiate all seven ring phases at $f_s=20\text{ MHz}$ ($\text{OSR}=200$), feeding rail-to-rail NRZ bits directly back to the 7-element resistor DAC. Natural ring rotation scrambles element mismatch with first-order DEM, while taking the differential sum $y[n]=y_N[n]-y_P[n]$ cancels even-order distortion and common-mode supply drift.

\subsection{Gain-Boosted Linear V-to-I Conversion}
In a closed-loop VCO $\Delta\Sigma$ ADC, in-band third-harmonic distortion scales quadratically with the control-voltage swing seen by the V-to-I stage ($\text{HD3}\propto\Delta V_{\text{ctrl}}^2$) and inversely with the open-loop degeneration gain. As shown in Figure~\ref{fig:schematics}(b), two techniques linearize this stage cleanly:
\begin{itemize}[leftmargin=*,itemsep=2pt]
  \item \textbf{Local Feedback Linearization:} A resistive $1{:}4$ divider attenuates the integrator output into a PMOS-input auxiliary OTA ($A_0\approx35\text{ dB}$), which forces the V-to-I resistor drop to track the divided control voltage with $<2\%$ residual $V_{GS}$ error. Because this auxiliary loop operates locally around the V-to-I transistor, it raises effective degeneration loop gain by more than $6\times$ without destabilizing the main integrator.
  \item \textbf{Ratio-Tracked Current Subtraction:} Because the ring VCO requires a small bias current at $5\text{ MHz}$ while the feedback resistor operates at lower impedance for high linearity, a matched third auxiliary OTA generates a ratio-tracked subtraction current using a shared central interdigitated $3{:}3{:}4$ resistor array. Supply and process variations in sheet resistance cancel across P, N, and reference branches, keeping the mid-scale operating point tightly centered across PVT and $V_{DD}\pm10\%$.
\end{itemize}
Operating at $f_s=20\text{ MHz}$ ($\text{OSR}=200$) with this linearized V-to-I stage holds edge-of-band $14.65\text{ kHz}$ $\text{HD3}$ to $-79.3\text{ dBc}$ and mid-band $9.77\text{ kHz}$ $\text{HD3}$ to $-82.0\text{ dBc}$.

\subsection{Balanced \texorpdfstring{$4\times$}{4x} NRZ DAC Drivers for HD2 Suppression}
Full-transistor ALL-BSIM4 post-layout simulations reveal an important second-order effect invisible to behavioral digital models: minimum-size ($1\times$) XOR gates driving the $53.8\text{ fF}$ PEX bit line and $106\,\mu\text{m}$ RDAC resistor exhibit $612.9\text{ ps}$ propagation-delay asymmetry ($|t_{pLH}-t_{pHL}|$, \texttt{scripts/run\_analog\_signoff.py}, superseding an earlier $372.9/49.1\text{ ps}$ lighter-load estimate while preserving the $4.9\times$ reduction) and slight P/N routing mismatch, limiting single-ended HD2 to $-46.1 / -46.8\text{ dBc}$ and differential HD2 to $-74.0\text{ dBc}$. Sizing all 14 feedback drivers as $4\times$-strength XOR cells and equalizing P/N metal-3 trace lengths reduces propagation skew $4.9\times$ to $125.3\text{ ps}$ and narrows P/N single-ended HD2 mismatch to $0.11\text{ dB}$ at $9.77\text{ kHz}$ ($-55.3$ vs.\ $-55.2\text{ dBc}$; $0.29\text{ dB}$ at $14.65\text{ kHz}$, $-53.3$ vs.\ $-53.6\text{ dBc}$). In controlled ALL-BSIM4 flat-PEX comparisons, differential HD2 improves by $\mathbf{+19.9\text{ dB}}$ to $-93.9\text{ dBc}$, while 24-seed Pelgrom mismatch Monte Carlo (\texttt{v3\_mismatch.json}) predicts median differential HD2 of $-111.2\text{ dBc}$ (p95 $-101.3\text{ dBc}$).

\subsection{Zero-Static-Power Anti-Latchup Active Clamp}
Sampling a 7-stage ring at $f_s=20\text{ MHz}$ yields XOR Hamming distance $\min(14\Delta, 14-14\Delta)$ ($\Delta=f_{\text{VCO}}/f_s$), which peaks monotonically at $f_s/2=10\text{ MHz}$ where the incremental slope reverses. Because the zero-input equilibrium code is $3.5$, net feedback remains restoring across $10$--$15\text{ MHz}$ (code $7\to3.5$), and true net-feedback polarity inversion (irreversible latch-up) occurs only above $0.75 f_s=15.0\text{ MHz}$. A Miller-compensated two-stage active clamp (Figure~\ref{fig:schematics}(a)) sits alongside each OTA output: during normal operation it remains completely cut off ($<35\text{ nA}$ leakage, $0.0\%$ noise and distortion penalty), yet engages sharply during overload to hard-limit $f_{\text{VCO}}<15\text{ MHz}$ ($\le14.68\text{ MHz}$ worst-case peak) across all extreme corners. On the low side ($v_{\text{ctrl}}<0.375 V_{DD}$), \texttt{XM1} cuts off and \texttt{aux\_ota\_p} saturates (opening its local loop while the ring stalls), and safe recovery is driven by main-loop negative feedback ($y=0$ ramps $v_{\text{ctrl}}$ upward, verified from $0.059\text{ V}$ in \texttt{ovl\_ss162}).

\section{Stability and Noise Analysis}
\label{sec:analysis}
All circuit sign-off simulations were executed in \texttt{ngspice-47} using the tapeout-locked SkyWater \texttt{sky130A} BSIM4v5 PDK (\texttt{open\_pdks 0536d02d}). AC stability and noise analyses disable the KLU solver for full numerical precision, while post-layout transients enforce Gear integration, tight tolerances, $500\,\Omega$ Tiny Tapeout analog-mux source resistance, and $1\text{ pF}$ loads on all 16 digital pins.

\begin{figure}[t]
\centering
\includegraphics[width=\textwidth]{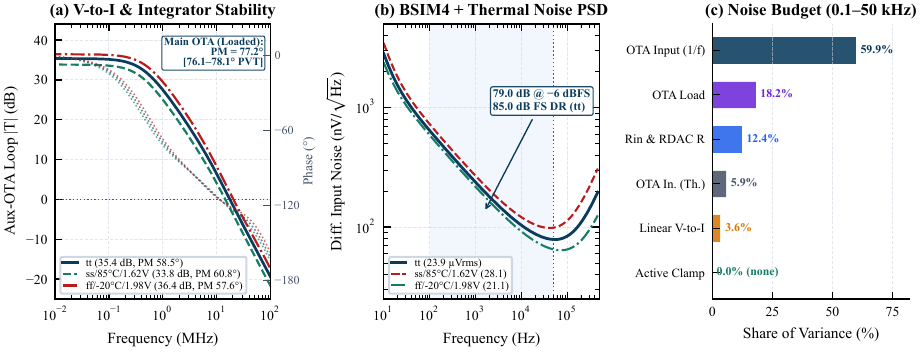}
\caption{Analog loop stability and full-path noise budgets: (a)~auxiliary V-to-I loop magnitude and phase across all 8 sign-off PVT + $V_{DD}\pm10\%$ corners ($\text{PM}=56.5^\circ$--$60.8^\circ$, $A_0=33.8$--$36.4\text{ dB}$, main loaded OTA $\text{PM}=77.2^\circ$ [$76.1^\circ$--$78.1^\circ$]); (b)~BSIM4 + resistor thermal differential input-referred noise PSD ($23.9\,\mu\text{V}_{\text{rms}}$ at \texttt{tt}, $21.1$--$28.2\,\mu\text{V}_{\text{rms}}$ PVT, $79.0\text{ dB}$ @ $-6\text{ dBFS}$, $85.0\text{ dB}$ FS DR); (c)~visual variance breakdown confirming the linear V-to-I adds only $3.6\%$ ($0.16\text{ dB}$) and the active clamp adds $0.0\%$.}
\label{fig:stb_noise}
\end{figure}

\subsection{Dual-Loop Stability}
Figure~\ref{fig:stb_noise}(a) shows the loop return ratio of the auxiliary V-to-I feedback loop simulated across all 8 sign-off PVT and $V_{DD}\pm10\%$ corners (\texttt{scripts/run\_analog\_signoff.py}). At typical silicon (\texttt{tt}, $27^\circ\text{C}$, $1.80\text{ V}$), the auxiliary loop achieves $35.4\text{ dB}$ DC gain, $17.5\text{ MHz}$ unity-gain bandwidth, and $58.5^\circ$ phase margin, remaining well damped across all 8 sign-off corners ($A_0=33.8$--$36.4\text{ dB}$, $\text{UGB}=14.4$--$20.4\text{ MHz}$, $\text{PM}=56.5^\circ$--$60.8^\circ$). Meanwhile, the main 5T OTA driving the full V3 $2.02\text{ pF}$ MIM + $1{:}4$ divider + clamp load maintains $77.2^\circ$ open-loop phase margin ($76.1^\circ$--$78.1^\circ$, $A_0=40.1$--$43.3\text{ dB}$, $\text{UGB}=9.6$--$15.7\text{ MHz}$ across the exact same 8 sign-off corners in \texttt{v3\_ac\_noise.json})~\cite{tian2001}.

\subsection{Full-Path Noise Budget}
Referred to the differential input, full-path noise PSD obeys
\begin{equation}
  S_{v,\text{in}}(f) = 2\!\left[4kT R_{\text{in}}\!\left(1+\frac{R_{\text{in}}}{R_{d,\text{eq}}}\right)
  + \left(1+\frac{R_{\text{in}}}{R_{d,\text{eq}}}\right)^{\!2}\! S_{v,\text{OTA}}(f)\right]
  + S_{v,\text{V2I}}(f),
\end{equation}
where $R_{d,\text{eq}}=R_d/7$ sets an OTA noise gain of $1.335$ and common-mode $V_{\text{ref}}$ divider noise cancels differentially. Figure~\ref{fig:stb_noise}(b) plots the complete BSIM4 plus $4kTR$ thermal noise PSD from $10\text{ Hz}$ to $500\text{ kHz}$: total integrated differential noise over $100\text{ Hz}$--$50\text{ kHz}$ is $23.9\,\mu\text{V}_{\text{rms}}$ at \texttt{tt} ($79.0\text{ dB}$ SNR at $-6\text{ dBFS}$ and $85.0\text{ dB}$ full-scale dynamic range), spanning $21.1\,\mu\text{V}_{\text{rms}}$ (\texttt{ff}/$-20^\circ\text{C}/1.98\text{ V}$) to $28.2\,\mu\text{V}_{\text{rms}}$ (\texttt{ss}/$85^\circ\text{C}/1.62\text{ V}$). The visual variance breakdown in Figure~\ref{fig:stb_noise}(c) confirms that main-OTA $1/f$ noise dominates ($59.9\%$), input and DAC resistor thermal noise contributes $12.4\%$, the linear V-to-I stage adds only $3.6\%$ ($0.16\text{ dB}$), and the active clamp contributes $0.0\%$.

\section{Prototype Implementation}
\label{sec:impl}
\subsection{Dual-Mode On-Chip \texorpdfstring{$\text{Sinc}^3$}{Sinc3} CIC Decimator}
To slash external I/O rate and switching power without sacrificing raw diagnostic observability, the lower tile integrates a hardened 467-cell third-order $\text{Sinc}^3$ CIC first-stage decimator ($R=64$). Controlled by an unsynchronized static configuration strap (\texttt{ui\_in[0]}, changed only while \texttt{rst\_n = 0} or \texttt{clk = 0} so \texttt{dlclkp\_1} clock-gating and output \texttt{mux2\_4} selectors remain glitch-free; live asynchronous toggling risks ICG/mux glitches and 3 stale CIC frames):
\begin{itemize}[leftmargin=*,itemsep=2pt]
  \item \textbf{Default PCM Mode (\texttt{ui\_in[0] = 0}):} Computes the differential phase count $y_N-y_P$, filters through three Hogenauer-pruned integrator and time-shared comb stages (verified by \texttt{test/verify\_cic.py}: $0.781\text{ LSB}_{\text{rms}}$ wideband AC / $0.820\text{ LSB}_{\text{rms}}$ total incl.\ $-0.25\text{ LSB}$ floor bias; $0.141\text{ LSB}_{\text{rms}}$ in $0$--$50\text{ kHz}$ $\to 97.2\text{ dB}$ SQNR @ $\pm14{,}336$ FS, dominated by the un-shaped output-stage \texttt{sub\_y[15:1]} LSB drop at $0.135\text{ LSB}_{\text{rms}}$ vs.\ $0.048\text{ LSB}_{\text{rms}}$ from Hogenauer $i_2/i_3$ pruning, a $7.8\times$ variance ratio with weak negative correlation $\rho=-0.053$), and outputs a 15-bit signed PCM word alongside a 50\%-duty data-ready strobe (\texttt{DRDY}) at $312.5\text{ kS/s}$ ($1.5\,\mu\text{s}$ setup and $1.7\,\mu\text{s}$ hold around each rising edge). Because external pads toggle $64\times$ slower, full-chip power \emph{drops} by $97\,\mu\text{W}$ ($54\,\mu\text{A}$) compared with raw streaming. Reaching the full $50\text{ kHz}$ specification bandwidth requires a lightweight host-side low-pass FIR stage plus $\text{Sinc}^3$ droop compensation ($-1.11\text{ dB}$ at $50\text{ kHz}$; first alias band at $262.5\text{ kHz}$ attenuated $-44.3\text{ dB}$, $<0.01\text{ dB}$ SNDR impact).
  \item \textbf{Raw Debug Mode (\texttt{ui\_in[0] = 1}):} Integrated clock-gating cells halt the entire CIC clock tree (zero switching noise) and route all 14 sampled ring phases plus both unsampled VCO monitors directly to the output pads through $4\times$ multiplexers.
\end{itemize}

\begin{figure}[t]
\centering
\includegraphics[width=0.52\textwidth]{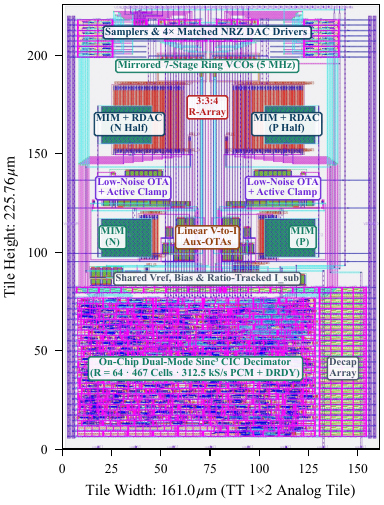}
\caption{Annotated die layout ($161.0\times225.76\,\mu\text{m}^2$, SkyWater 130-nm $1\times2$ tile). Functional blocks show the symmetric analog core (dual MIM integrators, linear V-to-I auxiliary OTAs, matched $4\times$ NRZ DAC drivers) isolated from the bottom 467-cell dual-mode $\text{Sinc}^3$ CIC decimator.}
\label{fig:layout}
\end{figure}

\subsection{Procedural Floorplan and Physical Sign-Off}
Figure~\ref{fig:layout} displays the procedurally generated layout (\texttt{layout/gen\_layout.py}, authored and iterated entirely through Python scripts and AI coding agents without GUI editing; $161.0\times225.76\,\mu\text{m}^2$, $76{,}609$ layer rectangles and $63{,}519$ contacts/vias across \texttt{met1}--\texttt{met4}). The upper analog tile maintains strict vertical mirror symmetry around the central interdigitated $3{:}3{:}4$ VCO resistor array: the $20\text{ MHz}$ samplers and $4\times$ matched XOR drivers sit along the top edge closest to the digital pins; the mirrored 7-stage ring VCOs sit directly beneath them inside deep substrate guard rings; the 42-strip resistor DACs, dual MIM integration capacitors, low-noise common-centroid OTAs with abutted active clamps, and the linear V-to-I auxiliary OTAs occupy the quiet central core; and the shared reference and ratio-tracked bias row separates the analog core from the lower digital region.

A dedicated quiet decoupling row isolates the analog bias from the bottom hardened 467-cell \texttt{vco\_cic\_decim} macro ($122.7\times71.2\,\mu\text{m}^2$, routed strictly in \texttt{met1}--\texttt{met3}), while vertical \texttt{met4} tracks carry the 14 raw phases cleanly down into the CIC input multiplexers and $132\times\texttt{decap\_12}$ cells stiffen the right-side power rail. Final physical sign-off on the taped-out \texttt{b3f02de} GDS confirms:
\begin{itemize}[leftmargin=*,itemsep=2pt]
  \item \textbf{Magic DRC:} \textcolor{okgreen}{\textbf{0 errors}} across the complete merged GDS and \texttt{vco\_cic\_decim} macro (\texttt{drc(full)}).
  \item \textbf{Netgen LVS:} \textcolor{okgreen}{\textbf{Circuits match uniquely}} across all $53/53$ top-level pins ($53/53$ analog PFETs incl.\ \texttt{XMvrst}, $0$ property errors).
  \item \textbf{Tiny Tapeout Precheck \& Analytical Physical Budgets:} \textcolor{okgreen}{\textbf{16 / 16 PASS}} (zero \texttt{met5} obstruction, full pin/boundary/KLayout DRC compliance); hand-calculated budgets in \texttt{scripts/calc\_phys\_budgets.py} confirm antenna ratios $2.5$ (\texttt{vg\_m1}) / $1.8$ (\texttt{vs}) ($\ll400$, diffusion-protected), analog IR drop $\le2.36\text{ mV}$ ($0.13\%$ $V_{DD}$), \texttt{met1} EM margin $13.5\times$, and interdigitated RARR gradient mismatch $31.9\text{ ppm}$.
  \item \textbf{Digital OpenSTA \& Full-Chip BSIM4 PEX Hold:} 3-corner OpenRCX+OpenSTA (\path{digital/macro/run_all_sta.sh}): $+29.2\text{ ns}$ macro / $+23.9\text{ ns}$ top+macro setup (\texttt{ss}), $+0.11\text{ ns}$ internal reg-to-reg hold (\texttt{ff}), and $+0.050\text{ ns}$ (\texttt{tt}) / $+0.270\text{ ns}$ (\texttt{ss}) / $+0.023\text{ ns}$ nominal (\texttt{ff}; $-0.077\text{ ns}$ w/ $100\text{ ps}$ unc under conservative PDK rules, $+0.045\text{ ns}$ MET under ORFS rules) on the \texttt{analog}$\to$\texttt{CIC} boundary---verified clean on taped-out silicon by the 9,817-FET BSIM4 PEX transient (\path{scripts/run_pex_hold_check.py}, \path{digital/macro/pex_hold_report.txt}; \textbf{0 negative PEX caps}).
\end{itemize}

\section{Post-Layout Verification Results}
\label{sec:results}
\subsection{100\% ALL-BSIM4 C-Only Flat-PEX Spectra}
\begin{figure}[t]
\centering
\includegraphics[width=\textwidth]{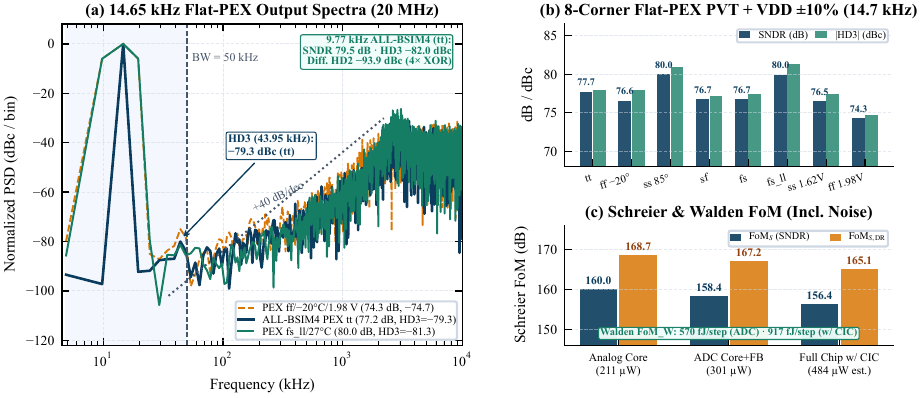}
\caption{Post-layout dynamic linearity, PVT robustness, and energy efficiency: (a)~overlaid $14.65\text{ kHz}$ ($\text{HD3}=43.95\text{ kHz}$ strictly in-band) flat-PEX output spectra at \texttt{tt} (100\% ALL-BSIM4, $77.2\text{ dB}$, $\text{HD3}=-79.3\text{ dBc}$), \texttt{fs\_ll} ($80.0\text{ dB}$, $\text{HD3}=-81.3\text{ dBc}$), and worst-case \texttt{ff}/$-20^\circ\text{C}/1.98\text{ V}$ ($74.3\text{ dB}$), with inset summary of the $9.77\text{ kHz}$ ALL-BSIM4 run ($79.5\text{ dB}$, $\text{HD2}=-93.9\text{ dBc}$); (b)~8-corner post-layout PVT and $V_{DD}\pm10\%$ SNDR and $|\text{HD3}|$; (c)~Schreier $\text{FoM}_S$ and Walden $\text{FoM}_W$ including full-path BSIM4 and resistor thermal noise.}
\label{fig:spectra}
\end{figure}

All sign-off transients are pre-silicon \texttt{ngspice-47} simulations on \textbf{C-only flat PEX} netlists (Magic \texttt{MODE=pexc}/\allowbreak\texttt{pexc\_core}, \texttt{cthresh=0.01 fF}, omitting wire resistance/IR/EM). To eliminate modeling optimism from behavioral digital gates, the analog+feedback core ($1{,}842$ BSIM4 transistors excluding the CIC macro, zero XSPICE abstractions) was simulated at $-6\text{ dBFS}$ ($\pm0.30\text{ V}_{\text{pk}}$ differential) with $\Delta t_{\max}=0.5\text{ ns}$. Figure~\ref{fig:spectra}(a) shows raw output spectra at coherent $f_{\text{in}}=14.65\text{ kHz}$ ($N=4096$, 10 in-band bins, $\text{HD2}=29.30\text{ kHz}$, $\text{HD3}=43.95\text{ kHz}$ strictly in-band).

Evaluated after the bit-accurate on-chip $\text{Sinc}^3$ CIC ($R=64$) response (\texttt{scripts/export\_v3\_report\_data.py}), ALL-BSIM4 \texttt{tt} SNDR reaches $\mathbf{77.2\text{ dB}}$ ($\text{HD2}=-89.6\text{ dBc}$, $\text{HD3}=-79.3\text{ dBc}$) at $14.65\text{ kHz}$ (\texttt{raw\_rect}: $76.7\text{ dB}$, $\text{HD2}=-87.6\text{ dBc}$, $\text{HD3}=-80.1\text{ dBc}$; \texttt{raw\_hann}: $75.2\text{ dB}$). At $9.77\text{ kHz}$ ($N=2048$, single-cycle window, 5 in-band bins), post-CIC3 SNDR reaches $\mathbf{79.5\text{ dB}}$ ($\text{HD2}=-93.9\text{ dBc}$, $\text{HD3}=-82.0\text{ dBc}$), whereas the unwindowed raw single-cycle FFT yields $69.3\text{ dB}$ ($\text{HD2}=-76.3\text{ dBc}$, $\text{HD3}=-75.4\text{ dBc}$) due to short-record boundary sensitivity; accordingly, the $14.65\text{ kHz}$ ($N=4096$) run and independent AC \texttt{.noise} analysis provide the conservative baseline. Behavioral amplitude sweeps (\texttt{scripts/run\_amp\_sweep.py}, $N=65{,}536$) show a linear maximum stable amplitude (MSA) of $-1.5\text{ dBFS}$ ($\pm0.508\text{ V}_{\text{pk}}$ diff.), giving $83.5\text{ dB}$ linear MSA DR alongside the $85.0\text{ dB}$ nominal full-scale ($\pm0.604\text{ V}$) DR.

\subsection{8-Corner PVT + \texorpdfstring{$V_{DD}\pm10\%$}{VDD +/-10\%} Robustness}
Figure~\ref{fig:spectra}(b) presents the 8-corner post-layout PVT matrix spanning slow/fast MOSFET skews (\texttt{tt}, \texttt{ff}, \texttt{ss}, \texttt{sf}, \texttt{fs}, \texttt{fs\_ll}), temperature ($-20^\circ\text{C}$ to $85^\circ\text{C}$), and supply voltage ($1.62\text{ V}$ to $1.98\text{ V}$) at edge-of-band $14.65\text{ kHz}$. These 8 corner sweeps pair the flat C-only PEX analog core with ideal XSPICE behavioral feedback gates (\texttt{sim/so\_tran.py mode=pex dig=1}) to isolate analog PVT linearity across all 8 corners (transistor-level feedback HD2 and dynamic power are verified by the 100\% ALL-BSIM4 \texttt{dig=0} runs above). Every corner locks cleanly to $5.0\text{ MHz}$ with zero limit cycling, spanning $\mathbf{74.3\text{--}80.0\text{ dB}}$ CIC SNDR ($72.6$--$77.0\text{ dB}$ raw Hann; $\text{HD3}=-74.7$ to $-81.3\text{ dBc}$).

\begin{figure}[t]
\centering
\includegraphics[width=\textwidth]{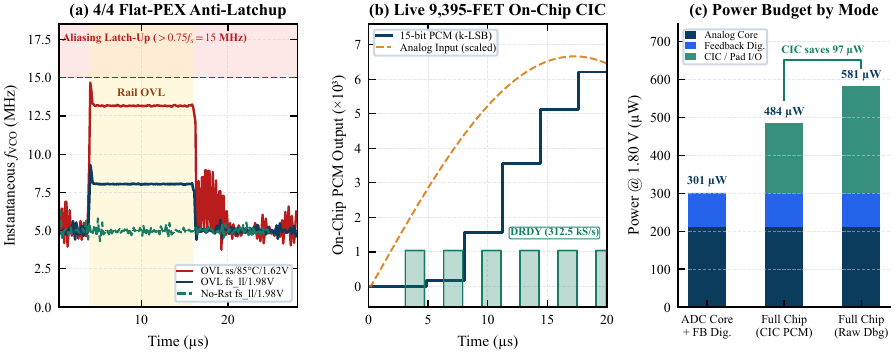}
\caption{Transient robustness, live full-chip decimation, and operating-mode power: (a)~4/4 post-layout flat-PEX anti-latchup stress recoveries (rail overload and unreset startup at extreme corners stay strictly below $0.75 f_s=15\text{ MHz}$ and re-lock to $5.0\text{ MHz}$); (b)~unmodified 9,395-FET full-chip post-layout transient showing live on-chip $\text{Sinc}^3$ CIC 15-bit signed PCM steps and $312.5\text{ kS/s}$ \texttt{DRDY} pulses tracking the analog sine wave; (c)~power breakdown at $1.80\text{ V}$ showing that on-chip CIC decimation saves $97\,\mu\text{W}$ ($54\,\mu\text{A}$) versus raw 20-MHz pad streaming.}
\label{fig:clamp_cic}
\end{figure}

\subsection{Anti-Latchup Stress, Live Full-Chip CIC, and Power Breakdown}
Figure~\ref{fig:clamp_cic}(a) verifies all four post-layout flat-PEX anti-latchup stress scenarios across worst-case high- and low-voltage corners. Even under a $12\,\mu\text{s}$ rail-to-rail input overload at \texttt{ss}/$85^\circ\text{C}/1.62\text{ V}$ or \texttt{fs\_ll}/$1.98\text{ V}$, the active clamp holds peak instantaneous VCO frequency strictly below the $15.0\text{ MHz}$ ($0.75 f_s$) aliasing boundary ($14.7\text{ MHz}$ worst peak) and recovers to $5.0\text{ MHz}$ lock within microseconds of overload release. Unreset power-up tests similarly self-lock without manual intervention.

To verify the complete analog-to-digital handoff functionally end-to-end (pre-silicon $20\,\mu\text{s}$ functional/power run producing 6 PCM frames, not a long-FFT SNDR run), the unmodified 9,395-transistor pre-\texttt{XMvrst} full-chip C-only flat-PEX netlist (analog core plus all 467 CIC standard cells and $16\times1\text{ pF}$ pad loads; final \texttt{b3f02de} GDS has $9{,}817$ FETs) was simulated live in \texttt{ngspice-47}. Figure~\ref{fig:clamp_cic}(b) shows the actual on-chip 15-bit signed PCM staircase ($0\to6{,}211$) updating on every rising edge of the 50\%-duty $312.5\text{ kS/s}$ \texttt{DRDY} output while accurately tracking the differential sine input.

Figure~\ref{fig:clamp_cic}(c) breaks down TT power consumption at $1.80\text{ V}$ by operating mode. Reconciled block currents (\texttt{scripts/run\_analog\_signoff.py}: $42.57\,\mu\text{A}$ shared bias + $2\times36.15\,\mu\text{A}$ per half incl.\ OTAs, subtractor, mirrors, and oscillating ring = $114.87\,\mu\text{A}$ plus $+2.19\,\mu\text{A}$ PEX dynamic residual) total $117.1\,\mu\text{A}$ ($210.8\,\mu\text{W}$) for the analog core, while the $20\text{ MHz}$ samplers and $4\times$ XOR feedback drivers add $90.3\,\mu\text{W}$ ($50.2\,\mu\text{A}$), giving $301.1\,\mu\text{W}$ ($167.3\,\mu\text{A}$) for the complete ADC modulator. Enabling the live on-chip $\text{Sinc}^3$ CIC decimator and driving $16\times1\text{ pF}$ output loads brings estimated total chip power to $484.2\,\mu\text{W}$ ($268.9\,\mu\text{A}$, derived from the $1\times$-XOR full-chip gold run plus the $+6.77\,\mu\text{A}$ measured \texttt{xor2\_4} increment), saving $97.2\,\mu\text{W}$ ($54\,\mu\text{A}$) compared with toggling all 16 output pads at $20\text{ MHz}$ in raw debug mode ($581.4\,\mu\text{W}$ est.).

\subsection{Figures of Merit and Performance Summary}
Combining the noiseless ALL-BSIM4 PEX linearity with the full-path BSIM4 plus $4kTR$ thermal noise ($23.9\,\mu\text{V}_{\text{rms}}$, $79.0\text{ dB}$ at $-6\text{ dBFS}$) yields a realistic silicon SNDR of $75.0\text{ dB}$ at $14.65\text{ kHz}$ and $76.2\text{ dB}$ at $9.77\text{ kHz}$ ($85.0\text{ dB}$ full-scale DR). Figure~\ref{fig:spectra}(c) summarizes efficiency in Schreier and Walden figures of merit ($\text{BW}=50\text{ kHz}$, canonical \texttt{model/fft\_metrics.py:compute\_fom()}):
\begin{equation}
  \text{FoM}_S = \text{SNDR} + 10\log_{10}\!\left(\frac{\text{BW}}{P}\right),\qquad
  \text{FoM}_W = \frac{P}{2\,\text{BW}\cdot 2^{\text{ENOB}}}.
\end{equation}
The complete ADC modulator ($301\,\mu\text{W}$) achieves $\text{FoM}_S=\mathbf{158.4\text{ dB}}$ ($\mathbf{167.2\text{ dB}}$ nom.\ / $\mathbf{165.7\text{ dB}}$ MSA DR $\text{FoM}_S$, $\text{FoM}_W=\mathbf{570\text{ fJ/step}}$), while the analog core alone ($211\,\mu\text{W}$) reaches $160.0\text{ dB}$ ($168.7\text{ dB}$ DR, $399\text{ fJ/step}$). Charging the entire chip power budget including the live 467-cell on-chip $\text{Sinc}^3$ CIC decimator and $16\times1\text{ pF}$ pad loads ($484\,\mu\text{W}$) still yields $\mathbf{156.4\text{ dB}}$ full-chip $\text{FoM}_S$ ($\mathbf{165.1\text{ dB}}$ DR $\text{FoM}_S$, $917\text{ fJ/step}$). Table~\ref{tab:spec} summarizes the complete specifications and post-layout sign-off results.

\begin{table}[t]
\centering
\caption{Specification and post-layout sign-off summary (\texttt{sky130A}, $1.80\text{ V}$, $\text{BW}=50\text{ kHz}$).}
\label{tab:spec}
\footnotesize
\setlength{\tabcolsep}{5pt}
\begin{tabularx}{\textwidth}{@{} >{\raggedright\arraybackslash}p{4.3cm} >{\raggedright\arraybackslash}p{4.6cm} >{\raggedright\arraybackslash}X @{}}
\toprule
\textbf{Metric / Parameter} & \textbf{Design Target / Mode} & \textbf{Post-Layout Sign-Off Result} \\
\midrule
Process / Tile Footprint & \texttt{sky130A} 130-nm CMOS, $1\times2$ TT tile & $\mathbf{161.0\times225.76\,\mu\text{m}^2}$ ($0.036\text{ mm}^2$) \\
Supply / Clock / BW / OSR & $1.8\text{ V}\pm10\%$, $20\text{ MHz}$, $50\text{ kHz}$, $200$ & Locked $f_{\text{VCO}}=f_s/4=5.00\text{ MHz}$ across PVT \\
Full-Scale Input / Output Mode & $\pm0.60\text{ V}$ diff.\ / Dual-mode (\texttt{ui\_in[0]}) & \textbf{312.5 kS/s 15-bit PCM + DRDY} (or Raw 20 MHz) \\
\midrule
Loop Stability (Aux / Main OTA) & 8 sign-off corners (PVT + $V_{DD}\pm10\%$) & $\mathbf{58.5^\circ}$ [$56.5^\circ$--$60.8^\circ$] / $\mathbf{77.2^\circ}$ [$76.1^\circ$--$78.1^\circ$] \\
BSIM4 + Thermal Noise / DR & $0.1$--$50\text{ kHz}$ full analog path & $\mathbf{23.9\,\mu\text{V}_{\text{rms}}}$ \texttt{tt} ($21.1$--$28.2$ PVT; $\mathbf{85.0}$ nom.\ / $\mathbf{83.5\text{ dB}}$ MSA DR) \\
Active Clamp Penalty & $f_{\text{VCO}}<15\text{ MHz}$, $0\%$ noise penalty & $\mathbf{0.0\%}$ noise penalty, \textcolor{okgreen}{\textbf{4/4 flat-PEX PASS}} \\
\midrule
ALL-BSIM4 PEX SNDR & $1{,}842$-FET flat PEX, zero XSPICE gates & $\mathbf{77.2\text{ dB}}$ ($14.65\text{ kHz}$) / $\mathbf{79.5\text{ dB}}$ ($9.77\text{ kHz}$) \\
Differential HD2 / HD3 & Matched $4\times$ XOR ($125\text{ ps}$ skew, $4.9\times$) & $\mathbf{-89.6}$ to $\mathbf{-93.9\text{ dBc}}$ / $\mathbf{-79.3}$ to $\mathbf{-82.0\text{ dBc}}$ \\
8-Corner PVT + $V_{DD}\pm10\%$ & Flat-PEX analog + XSPICE dig.\ (\texttt{dig=1}, $14.65\text{ kHz}$) & $\mathbf{74.3\text{--}80.0\text{ dB}}$ CIC ($72.6$--$77.0\text{ dB}$ raw Hann) \\
\midrule
Realistic SNDR (PEX + Thermal) & Combined PEX + $23.9\,\mu\text{V}_{\text{rms}}$ noise & $\mathbf{75.0\text{ dB}}$ ($14.65\text{ kHz}$) / $\mathbf{76.2\text{ dB}}$ ($9.77\text{ kHz}$) \\
Power @ $1.80\text{ V}$ (ADC / Chip) & Modulator / Full-chip w/ live CIC ($16\times1\text{ pF}$) & $\mathbf{301\,\mu\text{W}}$ ADC / $\mathbf{484\,\mu\text{W}}$ est.\ w/ CIC (saves $97\,\mu\text{W}$) \\
Schreier $\text{FoM}_S$ / Walden $\text{FoM}_W$ & Including BSIM4 + thermal noise & $\mathbf{158.4\text{ dB}}$ ($\mathbf{167.2}$ nom.\ / $\mathbf{165.7}$ MSA DR, $\mathbf{570\text{ fJ}}$) ADC; $\mathbf{156.4}$ ($917\text{ fJ}$) w/ CIC \\
Physical Sign-Off & 0 DRC, Unique LVS, 16/16 Precheck & \textcolor{okgreen}{\textbf{0 DRC / Unique LVS (53/53 pins, 9,817 FETs) / 16/16 TT}} \\
\bottomrule
\end{tabularx}
\end{table}

\subsection{Planned Dual-Mode Bench Bring-Up (Pre-Silicon)}
Once SKY26e silicon returns (no hardware measurements exist yet), the Tiny Tapeout demo board's onboard RP2350 supplies a $20\text{ MHz}$ clock on \texttt{clk}, pulses \texttt{rst\_n} low for $2\,\mu\text{s}$, and waits $50\,\mu\text{s}$ for loop settling. With \texttt{ui\_in[0] = 0} (default), the host latches the first-stage $R=64$ 15-bit signed PCM word (\texttt{\{uio\_out[6:0], uo\_out[7:0]\}}) on each rising edge of \texttt{uio\_out[7]} (\texttt{DRDY}) at $312.5\text{ kS/s}$ and applies a lightweight digital low-pass FIR plus $\text{Sinc}^3$ droop compensation to reach the $50\text{ kHz}$ specification bandwidth. Setting \texttt{ui\_in[0] = 1} gates off the CIC clock and exposes both unsampled $5.0\text{ MHz}$ VCO monitors and all 14 raw phase bits for direct modulator characterization.

\section{Conclusion}
\label{sec:conclusion}
A 1.8-V pseudo-differential second-order closed-loop VCO $\Delta\Sigma$ ADC has been designed, post-layout verified, and signed off in SkyWater 130-nm CMOS inside a single $161.0\times225.76\,\mu\text{m}^2$ Tiny Tapeout $1\times2$ tile. Combining a $20\text{ MHz}$ sampling rate ($\text{OSR}=200$), a gain-boosted linear V-to-I stage, matched $4\times$ NRZ DAC drivers, a zero-static-power active anti-latchup clamp, and a clock-gated on-chip $\text{Sinc}^3$ CIC decimator yields $77.2$--$79.5\text{ dB}$ ALL-BSIM4 flat-PEX SNDR ($\text{HD2}=-89.6$ to $-93.9\text{ dBc}$, $\text{HD3}=-79.3$ to $-82.0\text{ dBc}$), $74.3$--$80.0\text{ dB}$ across 8 PVT and $V_{DD}\pm10\%$ analog-core PEX corners, and $158.4\text{ dB}$ ADC Schreier $\text{FoM}_S$ ($570\text{ fJ/step}$; $156.4\text{ dB}$ / $917\text{ fJ/step}$ full-chip with live CIC, $167.2\text{ dB}$ DR $\text{FoM}_S$), with 0 DRC, unique LVS, 16/16 Tiny Tapeout precheck, verified 3-corner BSIM4/OpenSTA timing, and 4/4 flat-PEX latch-up passes.

\FloatBarrier


\end{document}